# Investigation of Short- and Long-Term Memory Distribution in Optically Driven Non-Markovian Quantum Reservoirs

**Abbas Chimeh**

*Quantum Machine Learning Lab, Department of Physics, College of Science, University of Tehran, Tehran, Iran*

*Quantum Matter Lab, Department of Physics, College of Science, University of Tehran, Tehran, Iran*

*chimeh@ut.ac.ir*

Memory of past inputs is a central resource in quantum reservoir computing (QRC). Here, we investigate how delayed optical residual feedback shapes the temporal distribution of linear memory in an optically driven quantum reservoir. The system is an interacting network of two-level emitters driven coherently and subject to local amplitude damping. In the feedback mechanism, a weighted contribution from a previously stored reservoir state is reintroduced after a controlled delay, adding a second timescale to the dynamics. We evaluate the linear memory capacity as a function of the input-recall lag and distinguish the short-term response from the delayed long-term contribution that emerges around the feedback delay. We then examine how the integrated capacities of these two contributions depend on the local dissipation and residual-feedback rates. Our results show that delayed optical feedback can redistribute accessible memory across timescales, providing a means to control the temporal memory profile of an open quantum reservoir.

## I. INTRODUCTION

Quantum reservoir computing (QRC) [1] is a framework for processing temporal information in which an input sequence drives a quantum dynamical system and the measured system observables form a feature space for a trained readout. The reservoir dynamics provide the nonlinear transformation, while training is restricted to the output layer. Quantum systems are attractive reservoirs because coherent interactions and open-system dynamics offer a rich dynamical response for processing time-dependent signals.

The effectiveness of a reservoir for temporal processing depends on how much information about earlier inputs remains accessible at later times [2]. In dissipative reservoirs, this information generally fades as the input-recall lag increases, producing a short-term-memory (STM) response. However, signals with temporal correlations extending beyond the reservoir relaxation timescale motivate mechanisms for long-term memory (LTM). Recent work connected the dissipation-dependent STM optimum to the optical absorption spectrum of a quantum reservoir [3], while delayed non-Markovian dynamics were shown to generate an additional memory contribution near the imposed feedback delay [4].

Here, we investigate how dissipation and delayed optical residual feedback shape the temporal distribution of linear memory in an optically driven interacting of spin-like network of two-level optical emitters. We resolve the memory capacity as a function of input-recall lag, distinguish the initial short-lag contribution from the delayed long-term-memory revival, and compare the total STM and LTM capacities as functions of dissipation and optical residual feedback rate.

## II. THEORY

The simplest model of an interacting network of optically driven two-level emitters [Fig. 1(a)] is described by a transverse-field Ising Hamiltonian

$$H = \sum_{i<j} J_{ij}\, \sigma_x^{(i)} \sigma_x^{(j)} + h \sum_i \sigma_z^{(i)} + s_k \sum_i \sigma_y^{(i)}. \quad (1)$$

Here, the emitters are coupled through pairwise interactions of strength $J_{ij}$ along the $x$ direction, while a local transverse field $h$, oriented along the $z$ direction, sets the energy splitting of the two levels of each emitter. The coherent input in injected into this network through a $y$-directed drive, perpendicular to both the interaction and local-field axes, whose envelope is modulated by the sequence $s_k$ with a cycle $T_{in} = 1$. The interplay among the pairwise coupling of emitters, the local field, and the coherent drive – acting along three mutually orthogonal directions – gives rise to rich and nontrivial quantum dynamics, providing a suitable dynamical feature space for machine learning.

Dissipation plays an important role in QRC by suppressing persistent transients and promoting convergence toward a stable, input-dependent response. This behavior supports the fading-memory property, which ensures that the influence of past inputs gradually diminishes with their age [1]. In open quantum systems, natural relaxation arising from coupling to the environment provides a physical mechanism for establishing this property.

To model this relaxation mechanism, we introduce an independent local amplitude-damping channel for each emitter within the Markovian architecture of the Gorini–Kossakowski–Sudarshan–Lindblad (GKSL) master equation

$$\dot{\rho} = -i[H, \rho] + \sum_{i=1}^{3} (L_i \rho {L_i}^\dagger - \frac{1}{2} \{ {L_i}^\dagger L_i, \rho \}). \quad (2)$$

Here $\rho$ is the system density operator and $L_i = \sqrt{\gamma_i} \sigma_-^{(i)}$ is the local amplitude-damping Lindblad operator acting on emitter $i$ with equal decay rates $\gamma_i = \gamma$.

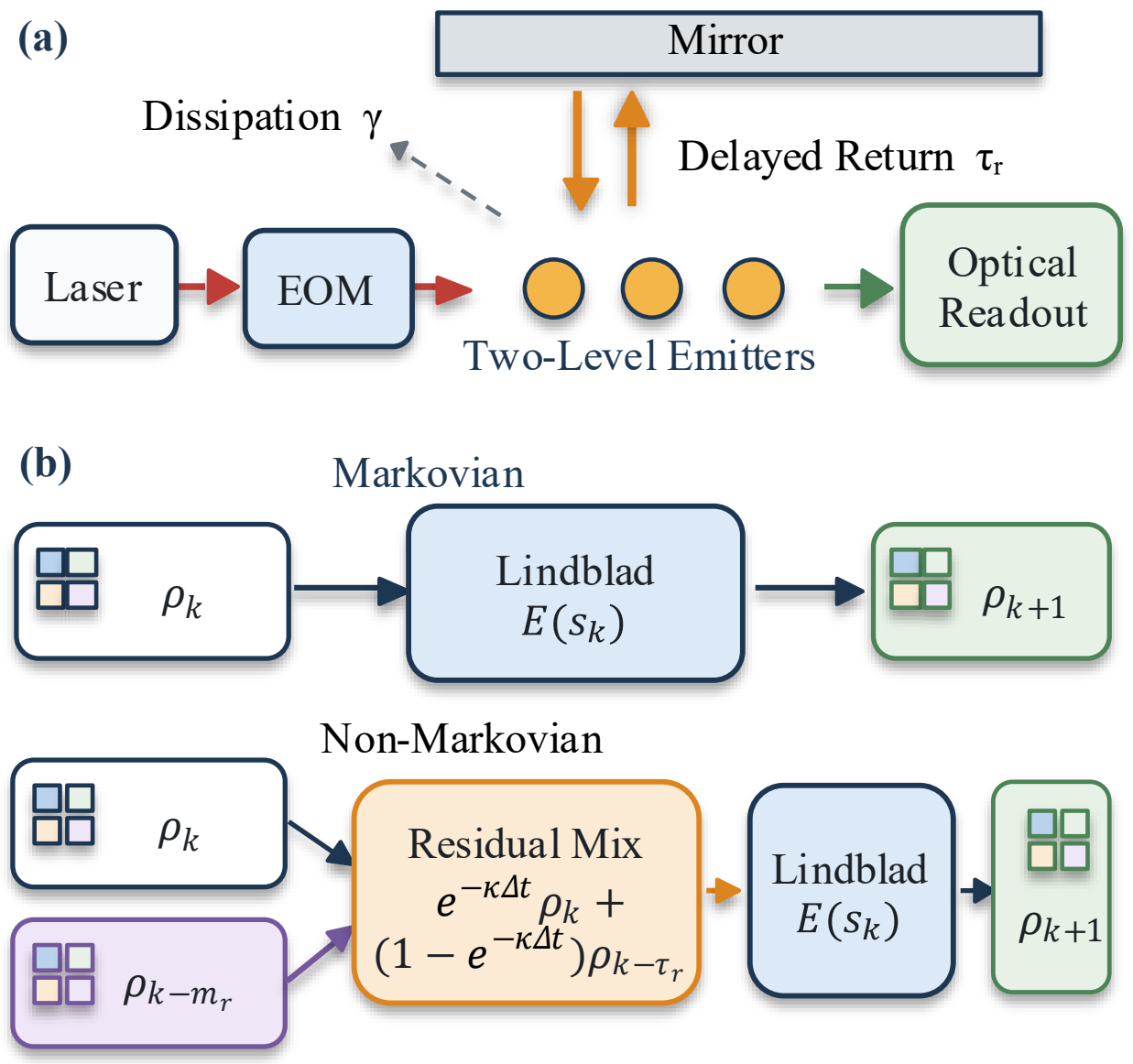

FIG. 1. (a) Quantum residual reservoir. A coherently modulated laser drives an array of interacting emitters. Radiative loss, optical readout, and reflector-mediated delayed feedback are indicated. (b) State-history schematic of the effective reservoir dynamics. Markovian evolution propagates the present state alone; the non-Markovian pathway combines the present state with a stored earlier state before open-system evolution.

## III. NON-MARKOVIAN RESIDUAL FEEDBACK

Beyond the Markovian dynamics described in Sec. II, we introduce non-Markovianity through an additional delayed information-injection pathway in Fig. 1(a). In this mechanism, the reservoir does not receive information exclusively through its current state – a contribution from a previously stored reservoir state is also fed back into the system after a controlled delay. We describe this process by an effective delayed residual map that combines the current reservoir state with the state retained from an earlier input interval:

$$R_{\tau_r}(\rho_k) = e^{-\kappa \Delta t} \rho_k + (1 - e^{-\kappa \Delta t}) \rho_{k-\tau_r}, \quad (3)$$

where $\Delta t$ is the evolution interval, residual feedback delay $\tau_r$ is the residual-feedback delay, and $\kappa$ is the feedback rate – with $\kappa = 0$ defining Markovian reference. The two controls have distinct roles. The residual feedback rate determines the relative weight assigned to the stored state, the feedback delay determines how far back into the system’s history the non-Markovian channel reaches. The control of residual feedback can therefore alter both the amplitude and temporal location of memory features for an optimum memory performance of QRC.

Equation (3) is a first-order effective approximation to delayed optical feedback: it retains the leading contribution associated with a single delayed return, rather than resolving the complete optical field. In a physical implementation, a fraction of the emitted light may be reflected and return to the emitters after a finite round-trip time. After coarse-graining the field propagation, the leading effect of this return is represented by a weighted contribution from the reservoir state retained at the corresponding earlier time. This reduced description is appropriate when one dominant return delay determines the relevant additional timescale and phase-sensitive propagation, frequency-dependent reflection, propagation losses, and multiple round trips do not need to be resolved. When such effects are important, a more detailed field-resolved feedback model is required. For $\kappa \geq 0$ and $\Delta t \geq 0$, the weights in Eq. (3) are nonnegative and sum to unity, so the update is a convex mixture of valid density operators.

The weighted combination in Eq. (3) is the feedback operation in this effective model, not a separate post-processing step: the delayed state is reintroduced before the subsequent GKSL evolution and therefore changes the reservoir state from which later observables are calculated. In the Markovian limit $\kappa = 0$, $\exp(-\kappa \Delta t) = 1$ and the delayed-state weight vanishes, so Eq. (3) returns the current state alone. The subsequent dynamics then reduce to the Markovian GKSL reservoir described in Sec. II. Accordingly, $\kappa = 0$ in Figs. 2 and 3 is the Markovian reference, whereas $\kappa > 0$ activates the delayed residual-feedback contribution. This state-update prescription follows the residual-reservoir construction discussed in Ref. [4].

## IV. MEMORY TASK

To evaluate the effectiveness of residual feedback in retaining information about past inputs, we apply the quantum residual reservoir (QRR) introduced in Sec. III to a memory-recall task within the framework of quantum reservoir computing (QRC). Specifically, we test how accurately previous input symbols can be reconstructed from the present reservoir observables. This provides a direct measure of the memory accessible to the QRC readout and allows us to determine whether delayed residual feedback enhances memory retention and retrieval, particularly at longer recall times.

For this purpose a readout feature vector $\mathbf{x}_k$ is constructed from local population observables measured during the reservoir response. For each integer input-recall lag $\tau$, an independent linear readout $\hat{y}(\tau) = \mathbf{w}(\tau)^{\mathsf{T}} \mathbf{x}_k + b(\tau)$ is trained to reconstruct the corresponding past input symbol $y(\tau) = s(k - \tau)$, where $\mathbf{w}(\tau)$ and $b(\tau)$ are the readout weights and bias, respectively. The readout is fitted by ordinary least squares on a training sequence and evaluated on an independent held-out sequence.

The reconstruction performance at each recall lag is quantified by the linear memory capacity defined as the square of the Pearson correlation coefficient between the target input and the corresponding readout prediction

$$C(\tau) = \mathrm{cov}^2 \, (\mathrm{y}, \, \hat{y}) / \sigma_{\mathrm{y}}^2 \, \sigma_{\hat{\mathrm{y}}}^2. \quad (4)$$

The resulting capacity ranges from zero to unity, with values approaching unity indicating a strong linear correspondence between the reconstructed and target inputs, and values near zero indicating little or no linear correlation.

## V. DISTRIBUTION OF MEMORY

Fig. 2 presents the linear memory capacity as a function of input-recall lag, $\tau$, for the Markovian reference and two representative non-Markovian residual-feedback conditions. The memory is averaged among 15 reservoir realizations with the shaded bands indicating the 95% confidence intervals across them. The residual-feedback delay is fixed at $\tau_r = 15$ throughout this study to focus on the effects of the local amplitude-damping rate $\gamma$ and residual-feedback rate $\kappa$ while keeping the temporal position of the delayed feature fixed. This choice is motivated by the $\kappa = 0$ reference, which shows that the short-lag Markovian memory has largely decayed by $\tau \approx 15$, whereas nonzero feedback produces a distinct feature around the imposed delay. The Markovian reference $\kappa = 0$ is then compared with feedback rates $\kappa = 0.2, 05$. The profiles exhibit an initial short-lag maximum, associated with the retention of recent input information during the reservoir dynamics, and, for nonzero feedback, an additional feature around the imposed delay. This delayed feature reflects the reintroduction of information from an earlier reservoir state through the residual feedback pathway. In contrast, a long tail in the Markovian profile can arise from slow relaxation alone. A distinct feature around the imposed feedback delay therefore provides a more direct indication of the additional history-dependent contribution.

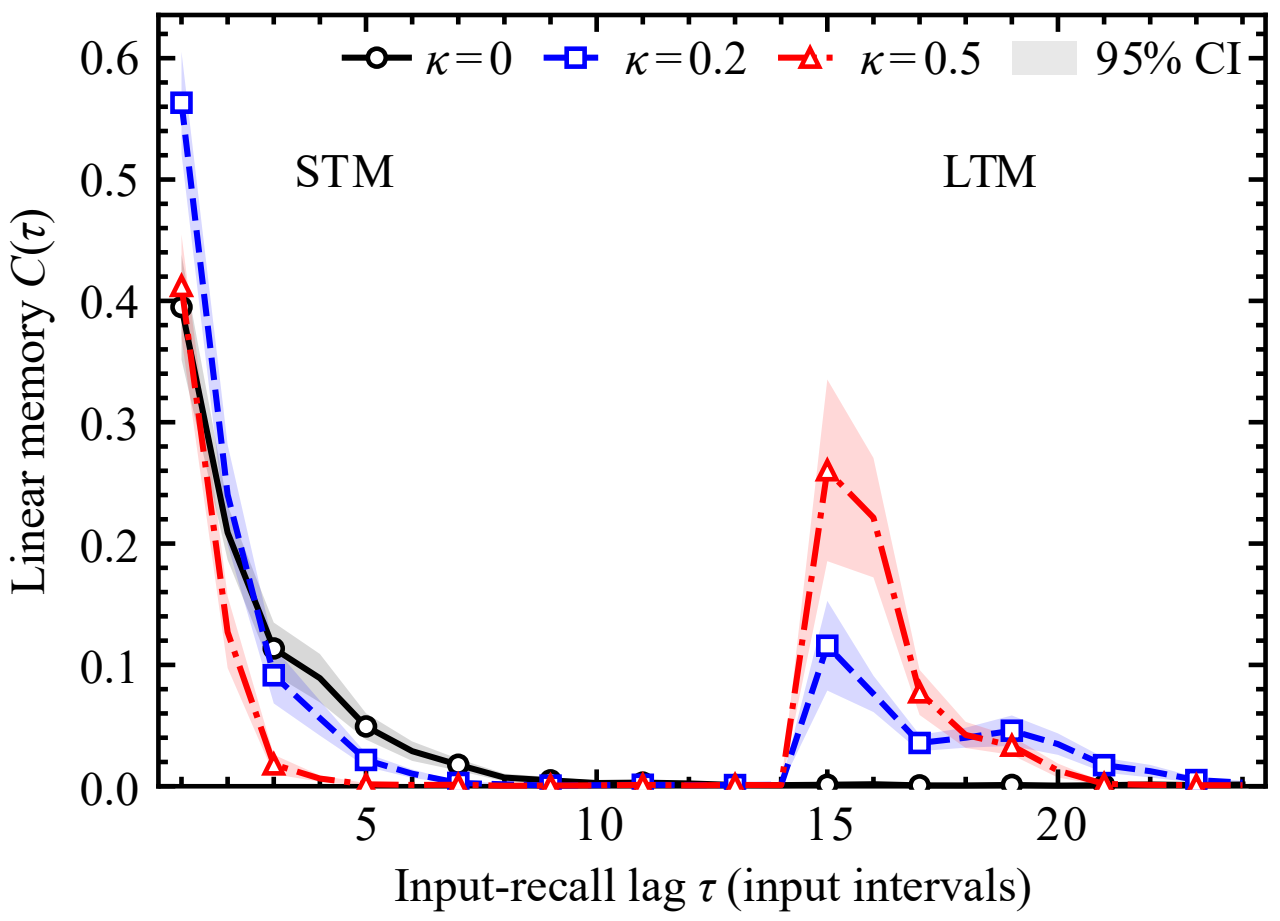

FIG. 2. Linear memory capacity, $C(\tau)$, as a function of input-recall lag $\tau$ for the Markovian reference $\kappa = 0$ and two non-Markovian residual-feedback conditions $\kappa = 0.2, 0.5$. The residual-feedback delay is fixed at $\tau_r = 15$, producing a delayed memory feature around $\tau = 15$. The STM and LTM labels indicate the short-lag and delayed-memory regions, respectively. The integrated contributions are evaluated over the fixed windows $1 \leq \tau \leq 8$) for STM and $14 \leq \tau \leq 23$ for LTM. The shaded bands represent 95% confidence intervals across the 15 reservoir realizations. The $\kappa = 0$ curve is the Markovian reference, for which the delayed-state contribution in Eq. (3) vanishes.

To quantify these two contributions separately, we divide the lag-resolved memory profile into two nonoverlapping regions. The short-term memory (STM) region extends from the first recall lag, $\tau = 1$, to the separating minimum at $\tau = 8$. The long-term memory (LTM) region is defined by the interval $14 \leq \tau \leq 23$, which captures the delayed feature around $\tau = 15$. Accordingly, the integrated capacities $M_{\mathrm{STM}}$ and $M_{\mathrm{LTM}}$ quantify the memory contained in the respective lag windows. This common definition allows the two contributions to be compared consistently as the system parameters are varied.

Having identified and separated the two memory contributions, we now examine their dependence on dissipation and residual feedback. Fig. 3 presents the central comparison of this work: the integrated STM and LTM capacities as functions of the local dissipation rate and the residual-feedback rate. Considering the two contributions separately allows us to distinguish an overall enhancement of accessible memory from a redistribution of memory between recent and more distant inputs.

Fig. 3(a) and 3(b) show the dependence of the STM and LTM capacities, respectively, on the amplitude-damping rate $\gamma$, for three residual-feedback conditions, $\kappa = 0, 0.2, 0.5$. The extended dissipation range allows the behavior of the capacities to be followed from weak damping through intermediate dissipation and into the strong-damping regime. Dissipation controls how rapidly input-dependent information is lost through local energy relaxation. At weak damping, correlations with earlier inputs can persist for relatively long times. Increasing the damping can initially improve the accessibility of some memory contributions, but sufficiently strong relaxation suppresses input-dependent correlations before they can be retrieved. Consequently, the capacities need not vary monotonically with $\gamma$: an intermediate dissipation rate can favor memory retrieval, whereas stronger damping eventually reduces it. Moreover, the STM and LTM contributions need not reach their maxima at the same dissipation rate. Their comparison therefore reveals whether the relaxation conditions that favor recent-input retrieval also favor the delayed memory contribution.

Fig. 3(c) and 3(d) show the STM and LTM capacities, respectively, as functions of the residual-feedback rate $\kappa$, for three fixed dissipation rates, $\gamma = 0.05, 0.1, 0.2$. The feedback delay remains fixed at $\tau_r = 15$ throughout this comparison. Whereas dissipation controls local energy relaxation, the residual-feedback rate determines the strength of the contribution reintroduced from the stored reservoir state. Increasing $\kappa$ therefore changes the relative influence of the delayed state, but does not necessarily increase the accessible memory monotonically. Depending on the dissipation rate, feedback can enhance the delayed contribution, redistribute memory away from the short-lag region, or modify both contributions. The separate STM and LTM curves are thus essential for identifying how the feedback pathway affects memory at the two timescales. The curves connect the sampled feedback rates and are intended to show the trends over the investigated parameter range.

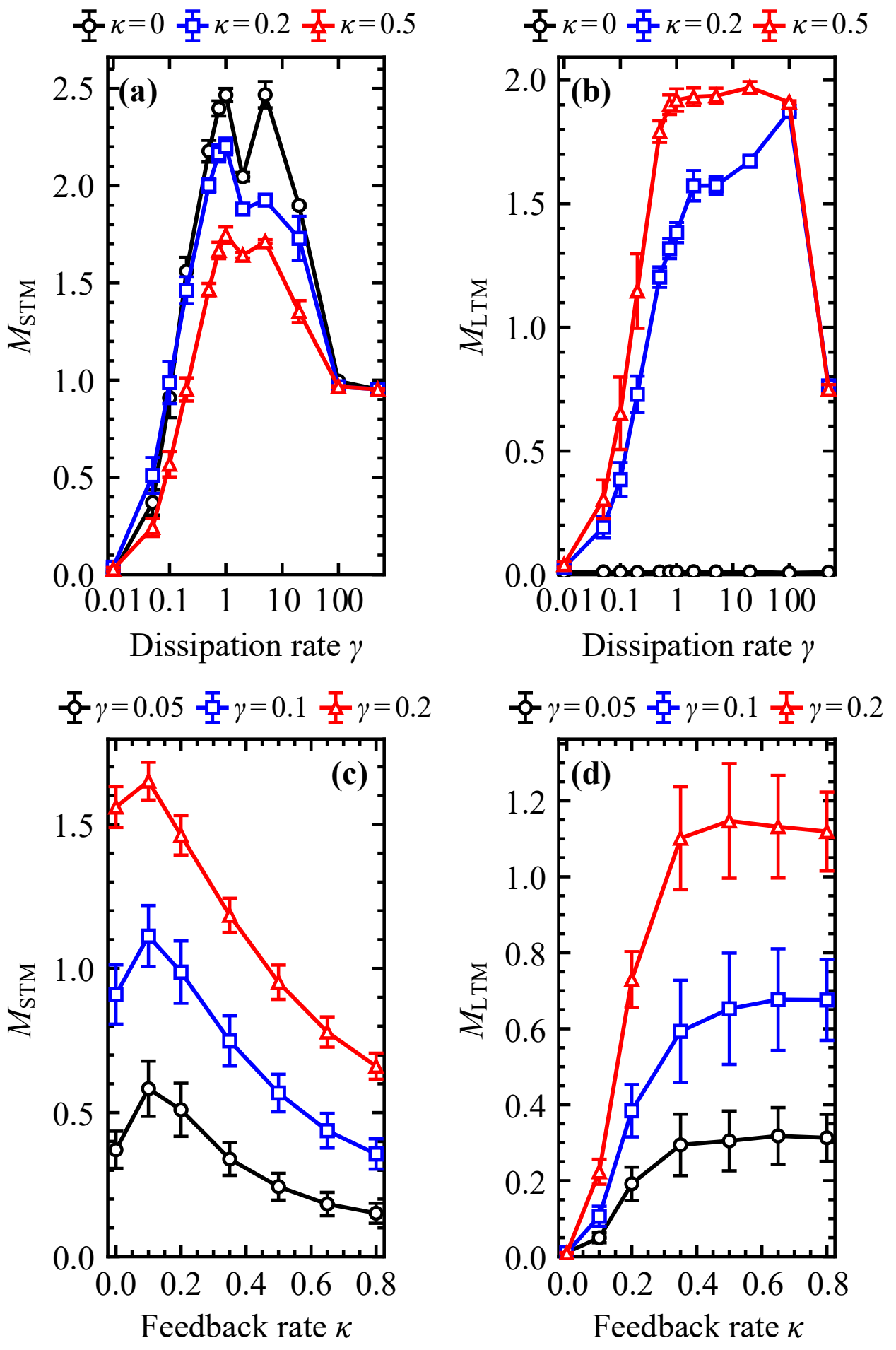

FIG. 3. Dissipation- and residual-feedback dependence of the integrated short-term and long-term linear memory capacities. (a) STM capacity, $M_{\mathrm{STM}}$, as a function of the local amplitude-damping rate $\gamma$, for $\kappa = 0, 0.2, 0.5$. (b) Corresponding LTM capacity, $M_{\mathrm{LTM}}$, versus $\gamma$. (c) STM capacity as a function of the residual-feedback rate $\kappa$, for three fixed damping rates, $\gamma = 0.05, 0.1, 0.2$. (d) Corresponding LTM capacity versus $\kappa$. The residual-feedback delay is fixed at $\tau_r = 15$ throughout. The capacities are obtained by summing the lag-resolved linear memory over the same fixed STM window $1 \leq \tau \leq 8$ and LTM window $14 \leq \tau \leq 23$ used in Fig. 2. Error bars indicate 95% confidence intervals across 15 reservoir realizations. Here, $\kappa = 0$ denotes the Markovian reference, whereas $\kappa > 0$ corresponds to active delayed residual feedback.

The two integrated contributions can also be considered together. We refer to their sum as the total memory contained in the two selected windows. This quantity helps distinguish a redistribution of memory between timescales from a net enhancement of accessible memory. For example, an increase in LTM accompanied by a comparable decrease in STM indicates a shift of accessible memory towards longer recall times. An increase in both contributions, on the other hand, indicates an enhancement across both timescales. Conversely, a change dominated by STM indicates that the effect is primarily associated with the short-term response. This defined total includes only the two selected regions; memory outside these windows remains part of the full lag-resolved profile but is not counted in this comparison.

Overall, the two figures provide complementary views of the role of delayed residual feedback. Fig. 2 identifies how memory is distributed over input-recall time and establishes the basis for distinguishing short- and long-term contributions. Fig. 3 then shows how these contributions are controlled by dissipation and feedback. Because the residual map reintroduces information from an earlier reservoir state, its influence is most directly identified through the delayed feature in the lag-resolved profile, rather than inferred from the delayed peak height alone. The integrated delayed contribution also depends on how much input-dependent structure survives until the earlier state is reintroduced. This makes the interplay between feedback and dissipation particularly important: feedback provides a pathway for delayed information retrieval, while dissipation determines how much of that information remains accessible.

## IV. CONCLUSIONS

We have investigated how delayed residual feedback reshapes the temporal distribution of linear memory in an optically driven open quantum reservoir. By introducing an additional information-injection pathway from an earlier reservoir state, the quantum residual reservoir provides a means of controlling memory beyond the response associated with the current input and local relaxation. Separating the initial short-lag response from a delayed memory revival allows us to distinguish short-term and long-term contributions that would otherwise be obscured in a single aggregate memory measure. Examining these contributions as functions of the dissipation and residual-feedback rates provides a framework for understanding their interplay and identifying operating regimes that favor memory at different timescales.